# Molecular Gating in Clay-Water Interaction

Diyi Cheng[1,§], Sanjana Srinivas[2,§], Chun Chang[3,§,*], Deyu Lu[4], Tuan Anh Pham[2], Yuxing Fei[5], Eric A. Dailing[6], Markus Bill[3], Kanokwan Tungkitkancharoen[7], Daewon Lee[1,5], Peter Ercius[8], Haimei Zheng[1,5,*]

**Affiliations:**

[1]Materials Sciences Division, Lawrence Berkeley National Laboratory, Berkeley, CA 94720, USA

[2]Materials Science Division, Lawrence Livermore National Laboratory, Livermore, CA, USA

[3]Energy Geosciences Division, Lawrence Berkeley National Laboratory, Berkeley, CA 94720, USA

[4]Center for Functional Nanomaterials, Brookhaven National Laboratory, Upton, NY 11973-5000

[5]Department of Materials Science and Engineering, University of California, Berkeley, CA 94720, USA

[6]Molecular Foundry, Lawrence Berkeley National Laboratory, Berkeley, CA 94720, USA

[7]Department of Mechanical Engineering, Massachusetts Institute of Technology, Cambridge, Massachusetts 02139, USA

[8]National Center for Electron Microscopy, Molecular Foundry, Lawrence Berkeley National Laboratory, Berkeley, CA 94720, USA

*Corresponding author E-mails: hmzheng@lbl.gov (H. Zheng), chunchang@lbl.gov (C. Chang)

[§]These authors contributed equally

**Abstract:**

Swelling clay is an important class of layered materials, whose interactions with water transform its structure and properties. However, directly probing and engineering molecular-level clay-water interactions remains challenging. Here, we report carbon dioxide ($CO_2$) nanobubbles direct swelling pathways of montmorillonite, modifying clay slurry viscosity over an order of magnitude. *In situ* liquid-phase electron microscopy reveals localized interlayer opening and delamination in deionized water, while $CO_2$-enriched solutions promote distributed crystalline swelling. Cryogenic electron microscopy, electron energy-loss spectroscopy, and isotope-ratio mass spectrometry correlate early-stage dynamic clay-water interactions with smaller interlayer spacings and reduced delamination of the aged clay in $CO_2$-enriched solutions. First-principles calculations reveal that bicarbonate and aqueous $CO_2$ favor water-intercalation, whereas adsorbed protons screen electrostatic repulsion. Such molecular gating effects allow initial water uptake while suppressing localized interlayer opening. This study bridges molecular speciation in clay-water interactions to macroscopic clay properties, offering a route to tune responsive layered materials.

# Introduction

Swelling clay materials expand to form ordered layered stacks or delaminated assemblies upon water entering clay interlayers. The clay-water interactions modify clay slurry viscosity, surface charge and permeability, properties that underpin applications across subsurface engineering, fluid transport and rheology in soils, critical mineral extraction, deep geological repository of nuclear waste (*1–8*) and environmental remediation (*9–12*). Montmorillonite (MMT), a 2:1 layered aluminosilicate material, is the principal swelling species in bentonite clays worldwide. MMT hydration is commonly described as in two sequential regimes: crystalline swelling, in which water molecules occupy the clay interlayer space, followed by osmotic swelling and possible delamination (*13*, *14*). The equilibrium structures of swelling clays in both regimes have been resolved by x-ray diffraction and cryogenic electron microscopy (cryo-EM) (*15*, *16*), whereas the early-stages of clay-water interactions has been studied primarily by simulation (*17–19*). The lack of direct information on dynamic clay-water interactions at the molecular-level limits the understanding and controlling of clay swelling pathways and emergent behaviours of clay materials.

$CO_2$ nanobubble water offers a possible means to regulate clay-water interactions. Dissolved $CO_2$ generates carbonic acid, bicarbonate and protons, while nanobubbles create long-lived gas domains with locally elevated dissolved-gas concentrations and charged interfaces (*20–24*). By introducing $CO_2$ nanobubble water to swelling clay hydration, it creates an opportunity to study rich physics and chemistry of clay interactions with various molecular species, as well as to engineer macroscopic properties of clay materials. In addition, although liquid-phase electron microscopy (LPEM) has been used to track diverse nanoscale materials transformations in liquid environments (*25*, *26*), it has not been able to reveal molecular-level clay-water interactions due to challenges in controlling the onset of clay hydration and electron beam impacts (*27*).

In this work, we use Wyoming bentonite as a model system to directly observe swelling clay (MMT) interactions with $CO_2$-nanobubble-enriched (NB) water, deionized (DI) water, and $CO_2$-saturated (SA) water. More than an order of magnitude reduced viscosity of clay slurries in NB water compared to those in DI water is achieved. Our *in situ* LPEM studies show that DI water initiates localized interlayer opening and delamination, whereas $CO_2$-enriched water produces uniform crystalline swelling. Cryo-EM captures the smaller steady-state interlayer spacings and preserved stacks stemming from differences in early hydration behaviours of clay in $CO_2$-enriched water and in DI water. Elemental analysis–isotope ratio mass spectrometry (EA–IRMS), electron energy-loss spectroscopy (EELS) and first-principles calculations support the mechanism in which proton adsorption suppresses swelling through electrostatic screening, while $CO_2$ and bicarbonate favour intercalation of water molecules. The interplay among these factors produces a molecular gating effect that couples microscopic clay-water interactions with clay structure and slurry properties.

# Results

## Reduced slurry viscosity in $CO_2$-enriched water

We first characterize the starting clay materials and the $CO_2$ nanobubble water (**Fig. 1a,b and fig. S1**). Natural bentonite contains MMT together with feldspars, quartz, calcite and other minor phases (*28*, *29*). Rietveld refinement identifies the principal MMT swelling species as $Na_{1.496}(Al_{3.5}Mg_{0.5})(Si_{7.75}Al_{0.25})O_{20}(OH)_4$ (**Fig. 1a and fig. S2).** Isomorphic substitution of Al for Si in tetrahedral sheets and Mg for Al in octahedral sheets (**Fig. 1b**) produces negative layer charges that govern hydration and cation exchange (*30*). NB water was generated by applying a high-shear $CO_2$ flow to deionized water. Its Tyndall scattering (**fig. S3**) and cryo-EM contrast (**fig. S1a**) are consistent with a stable nanobubble population that persists for more than four weeks. Most measured bubbles are 8–20 nm in diameter (**fig. S1b**). Comparison with DI and SA water separates hydration responses shared by dissolved $CO_2$ chemistry from those associated with a persistent nanobubble reservoir.

The three slurry samples show distinct macroscopic fluidic behaviours (**Fig. 1c and movies S1–S3**). Under gravity alone, the DI slurry formed a slowly thinning neck, whereas the NB and SA slurries thinned more rapidly and followed similar droplet-shape trajectories. The mean neck-thinning rates are measured as 1.76 mm $s^{-1}$ for DI, 7.24 mm $s^{-1}$ for NB water and 10.39 mm $s^{-1}$ for SA water, indicating variant slurry viscosities. Steady-shear rheometry confirms the difference. The steady-shear flow plots (**Fig. 1d**) can be described by the Herschel–Bulkley relation in formula (1),

$$\tau = \tau_y + K\dot{\gamma}^{\,n} \; (\tau > \tau_y) \quad (1)$$

where $\tau$ is the shear stress, $\tau_y$ is the yield stress, $\dot{\gamma}$ is the shear rate, $K$ is the consistency index and $n$ is the flow-behaviour index; material below $\tau_y$ is treated as unyielded (fitted parameters in **table S1**). (*31*) The rheological profiles of the DI, NB, and SA water sample series in a 30-day aging period demonstrate a distinct non-Newtonian, shear-thinning behaviour. All three slurries show increased viscosities during 30 days of ageing, consistent with continuous clay hydration. Across the measured shear-rate range, the NB and SA slurries remain more than an order of magnitude less viscous than the DI slurry. The SA slurry is slightly less viscous than the NB slurry, indicating that $CO_2$ concentration and nanobubble-mediated local environments may contribute differently to the bulk slurry properties.

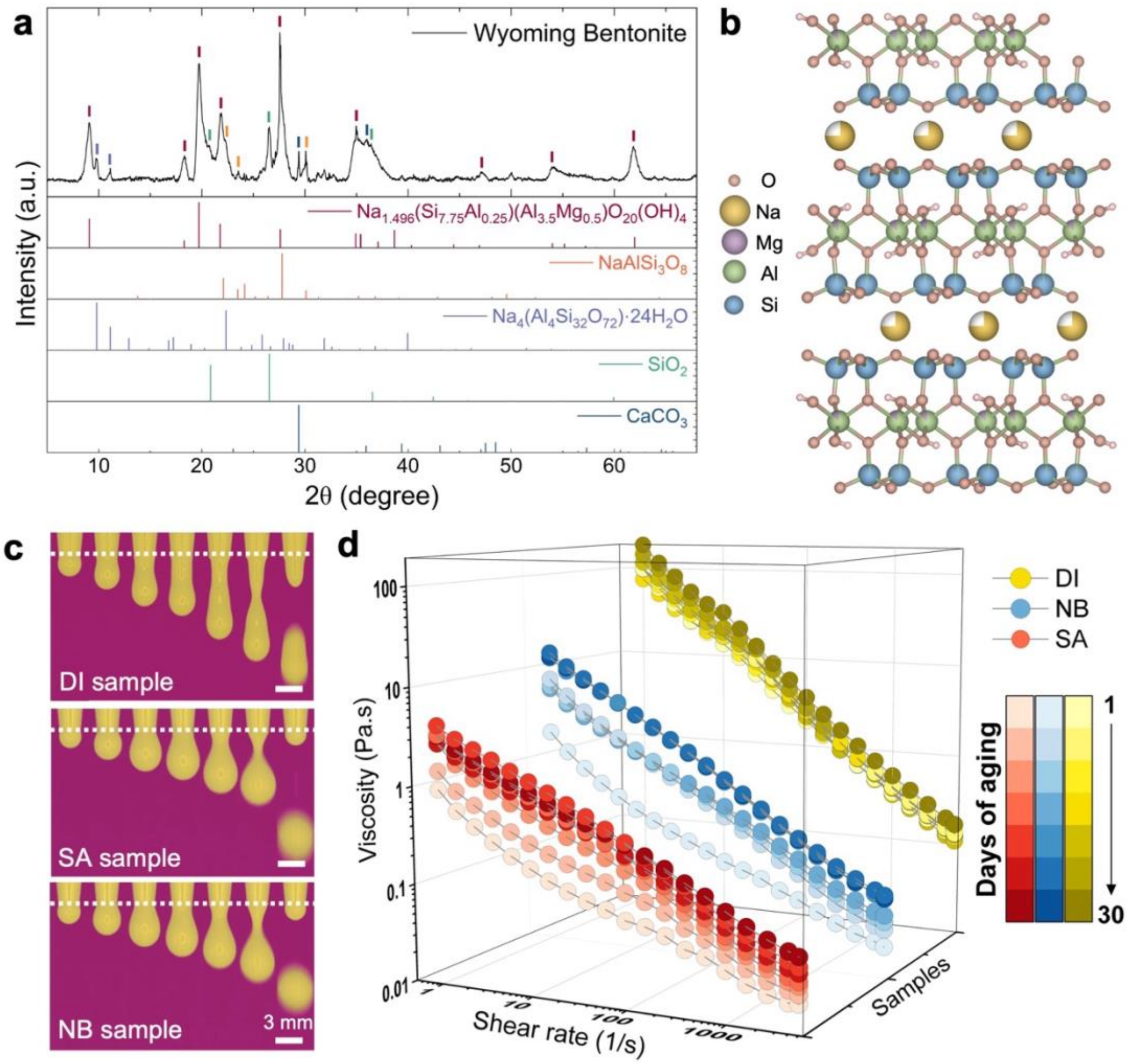

**Fig. 1**. **Macroscopic properties of bentonite particle and slurries.** **a**, XRD pattern of the Wyoming bentonite with the primary MMT component as $Na_{1.496}(Al_{3.5}Mg_{0.5})(Si_{7.75}Al_{0.25})O_{20}(OH)_4$. **b**, crystal structure of the Na-MMT phase identified from the XRD in **a**, showing a layered arrangement. **c**, Fluid dynamics visualization of bentonite slurries with DI, SA and NB solutions. The DI, SA and NB sample sequences shown in the graph span 6.48s, 0.478s, and 0.587s, respectively. **d**, Viscosity measurement of DI, SA and NB samples with respect to shear rates and length of aging.

Video-calibrated axisymmetric Basilisk simulations correlate droplet-scale trajectories with the internal flow fields (**fig. S4 and movies S4-S6**) using the parameters from **table S1**. With common nozzle geometry and assigned surface tension, the models reproduce the experimentally resolved growth, necking and pinch-off windows, revealing three distinct regimes. The NB slurry undergoes capillary-driven, shear-thinning pinch-off, with neck-localized deformation and near-complete yielding before rapid collapse. The SA slurry is likewise almost fully yielded, but the Herschel–Bulkley model predicts an earlier pinch-off. An effective Maxwell contribution is required to preserve the observed filament, consistent with transient tensile-stress storage. In contrast, the DI slurry behaves as a yield-dominated, highly viscous plug, with only about 5% of the drop yielding near last contact. The model reproduces DI slurry’s slow pre-terminal evolution but not its abrupt final collapse, indicating missing three-dimensional, time-dependent or extensional physics. The three slurry models appear to resist and release stress through distinct mechanisms: the NB slurry flows more readily under shear, the SA slurry retains an elastic memory of prior deformation, and the DI slurry deforms mainly through localized yielding. These simulations corroborate that microscopic aqueous environment changes induced by $CO_2$ addition and speciation directly impact slurry characteristics.

## $CO_2$ alters clay swelling behaviours

The differences observed in the fluid dynamics and viscosities of bentonite slurries indicate that $CO_2$ addition alters the clay-water interaction at molecular level. We next use electron microscopy to connect bulk rheology to nanoscale water uptake. Pristine bentonite shows uniform Al, Si and Na distributions (**Fig. 2a**), and its stacked sheets have an interlayer spacing of approximately 1 nm (**Fig. 2b**). To initiate hydration only during imaging, clay and solution are loaded on separate carbon-film TEM grids (**fig. S5**). Oxygen-plasma treatment makes the clay-bearing grid hydrophilic, whereas the untreated solution-bearing grid remains hydrophobic and retains isolated liquid pockets. After assembly, dry particles are distributed close to liquid pockets.

Under electron beam illumination, nearby pockets advance towards the clay particles and initiate water uptake by the clay. This asymmetric wetting geometry allows the first contact event to define the onset of hydration rather than an uncontrolled water uptake before imaging. Across the tested dose rates, only particles adjacent to liquid pockets swell and remote particles remain unchanged under prolonged exposure (**movies S7–S9**). These control experiments support hydration as the primary cause of the observed swelling behaviours, although they do not completely rule out the contributions from radiolysis.

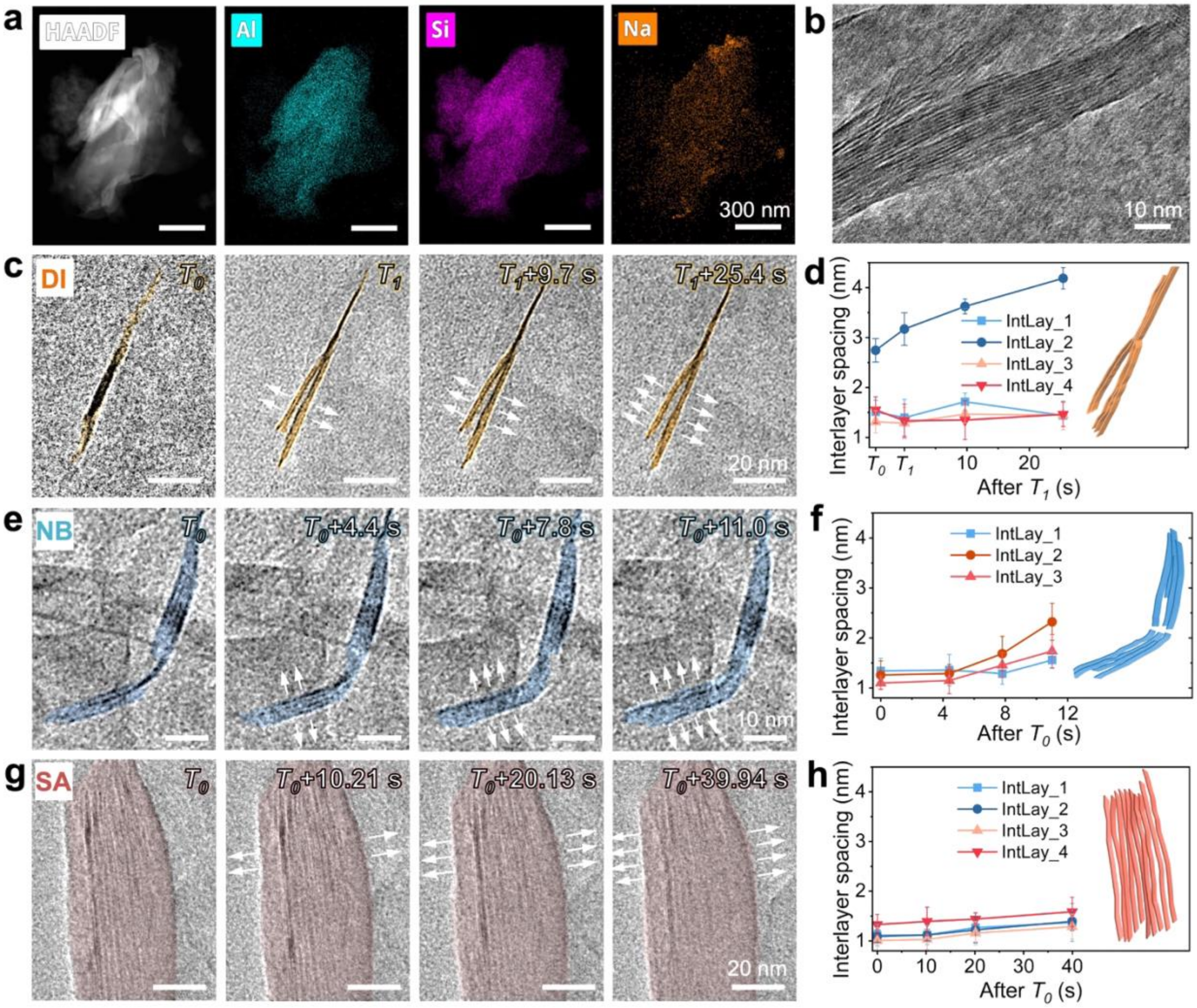

**Fig. 2**. ***In situ* LPEM observation of distinct bentonite swelling behaviours.** **a**, HAADF image and corresponding EDS elemental maps of pristine bentonite particles. **b**, HRTEM image of the pristine bentonite clay with layered nanostructure. **c**, **e**, **g**, *In situ* time-lapse image series capturing the clay swelling process in DI, NB, and SA water, respectively. The clay particles are false-colored yellow, blue, and pink to enhance visualization. **d**, **f**, **h**, Evolution of the bentonite interlayer spacing as a function of swelling time in DI, NB, and SA water, respectively. “IntLay” denotes “Interlayer”. Insets are the schematics illustrating the swollen clay morphology in each respective system.

In DI water, hydration is strongly localized (**Fig. 2c,d and movies S10, S13–S15**). After contact with a liquid pocket, one central interlayer opens while neighbouring interlayers remain nearly unchanged. The opening continues to widen for 25.4 s after the first detectable change, ultimately cleaving the particle. This trajectory shows that the transition from crystalline to osmotic swelling can begin at a small subset of interlayers rather than progressing uniformly through the stack. Layer-resolved measurements confirm expansion only between the second and third sheets, while neighbouring spacings remain nearly constant. The water uptake and separation in a single interlayer provides a driving force to the clay delamination inferred in the aged DI microstructure in the later part of analysis by cryo-EM.

In contrast, clay particles in NB water expand across several interlayers at comparable rates (**Fig. 2e,f and movies S11 and S16–S19**), and SA water produces a similar response (**Fig. 2g,h and movies S12 and S20**). In both $CO_2$-enriched waters, several adjacent interlayers expand together without a single opening dominating the trajectory. Layer-resolved plots distinguish this distributed response from the localized expansion observed in DI water. The swelling patterns are reproduced in other independently recorded datasets for each condition and across the additional particles in **movies S13–S20**, supporting water-chemistry-dependent pathways rather than isolated events. These observations establish that aqueous $CO_2$ changes not only the extent of hydration but also its spatial pathway. We propose that distributed initial water uptake reduces the probability of runaway opening at one interlayer and thereby limits subsequent delamination, providing a structural explanation for the lower viscosities of the NB and SA slurries.

Cryo-EM examines this hypothesis by preserving the hydrated structures in their near-native state after 25 days of ageing (**Fig. 3** and **fig. S6**). STEM–EDS mapping confirms that the imaged objects retain the elemental signature of clay after ageing. In DI water, swollen particles are more randomly arranged, and the high-angle annular dark-field (HAADF) images show spatially extensive diffuse contrast (**Fig. 3a**). This contrast is consistent with numerous delaminated sheets tilted out of the imaging plane rather than a single fractured stack. Such interpretation is supported by the split morphologies observed in additional DI samples (**fig. S7**). Particles in NB sample are more aligned and show less diffuse contrast (**Fig. 3b**), whereas SA-treated particles similarly retain stacked morphologies (**Fig. 3c**). HRTEM images resolve layered domains in the NB sample. Features assigned to nanobubbles appear adjacent to swollen clay particles (**Fig. 3e**), suggesting the presence of local $CO_2$ reservoirs. Interlayer-spacing analysis utilizes multiple visible swollen particles in each sample following the procedure in **fig. S8**. DI sample has the largest mean spacing, approximately 2.03 nm, whereas NB and SA samples have smaller mean values. And all three samples appear expanded relative to the approximately 1-nm pristine structure (**Fig. 3f**).

The agreement between retained stack morphology and reduced hydrated interlayer spacing provides independent, quantitative support for the early swelling behaviours observed by *in situ* LPEM. Localized early opening in DI water accompanies extensive delamination and a high-viscosity network, whereas distributed early expansion in $CO_2$-enriched water accompanies preserved clay stacks and lower viscosity. The observed microscopic clay behaviours provide the missing knowledge of solution-dependent interlayer dynamics at the onset of crystalline swelling, offering direct evidence of how altered aqueous chemistry impacts clay-water interaction and subsequent swelling behaviours.

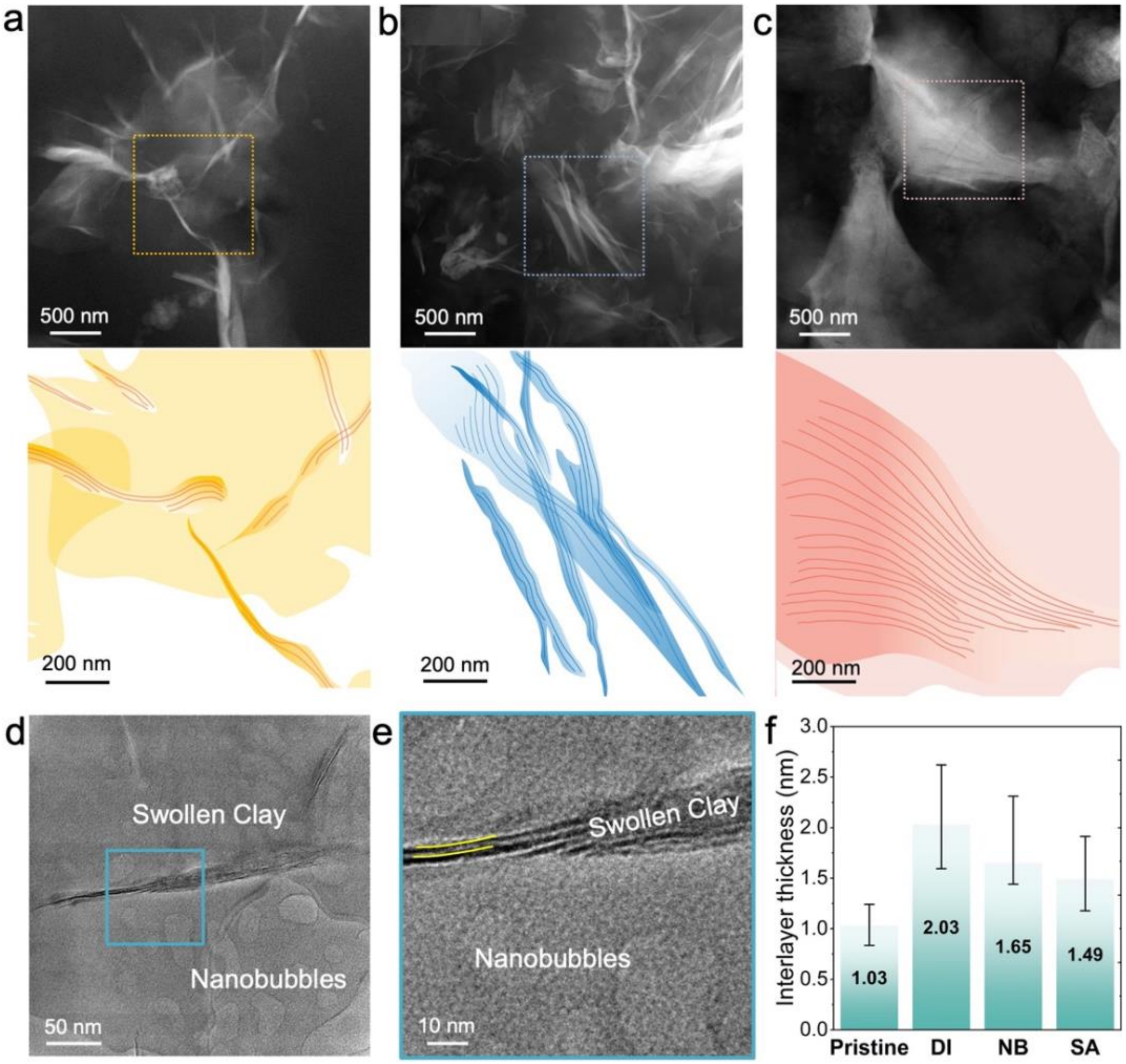

**Fig. 3. Cryo-TEM results of the swollen clay in aged slurries. a-c,** HAADF images of swollen bentonite slurries in DI, NB and SA water, respectively. The colored schematics under each HAADF image represents the swollen clay morphology in the boxed areas. Diffuse contrast is clearly observed in the DI sample. **d**, HRTEM image of the swollen clay particles in the presence of $CO_2$ nanobubbles. **e**, HRTEM image as the magnified view of the boxed region in **d**, showing clear layered structure of swollen clay in NB water. **f**, The statistics of interlayer spacings measured in pristine bentonite, DI, NB, and SA samples.

## $CO_2$ nanobubbles enhance carbon retention in clay

$CO_2$ addition changes proton activity and the concentrations of dissolved $CO_2$, carbonic acid and bicarbonate. The small but reproducible differences between NB and SA viscosity and interlayer spacing suggest that a persistent nanobubble reservoir may additionally affect carbon uptake and retention. We therefore use EA–IRMS to quantify carbon retained by clay after 30 days of ageing. All slurries were dried under atmospheric conditions and heated to 500 °C in the elemental analyser before detection. Pristine bentonite contains 0.21 wt.% carbon, consistent with naturally occurring organic matter, and the dried DI and SA samples contain similar amounts (**Fig. 4a**). The NB sample result shows approximately 0.1 wt.% more carbon on average. Comparing

NB sample with both DI and SA samples illustrates whether a persistent nanoscale reservoir alters carbon retention beyond exposure to dissolved $CO_2$ alone. The mean carbon content reported for the dried NB sample is approximately 0.29 wt.%, corresponding to an estimated $CO_2$-to-clay mass ratio of approximately 1.1%. Relative to the DI sample, this represents a reported 53.4% increase. These measurements are consistent with retention of carbon-bearing species when $CO_2$ nanobubble reservoirs are present, but they do not alone identify the composition or locations of the retained species. The absence of comparable carbon content in SA clay suggests that dissolved $CO_2$ in solution was not incorporated during clay hydration, or it was lost during ageing or drying when no persistent nanoscale reservoirs were present.

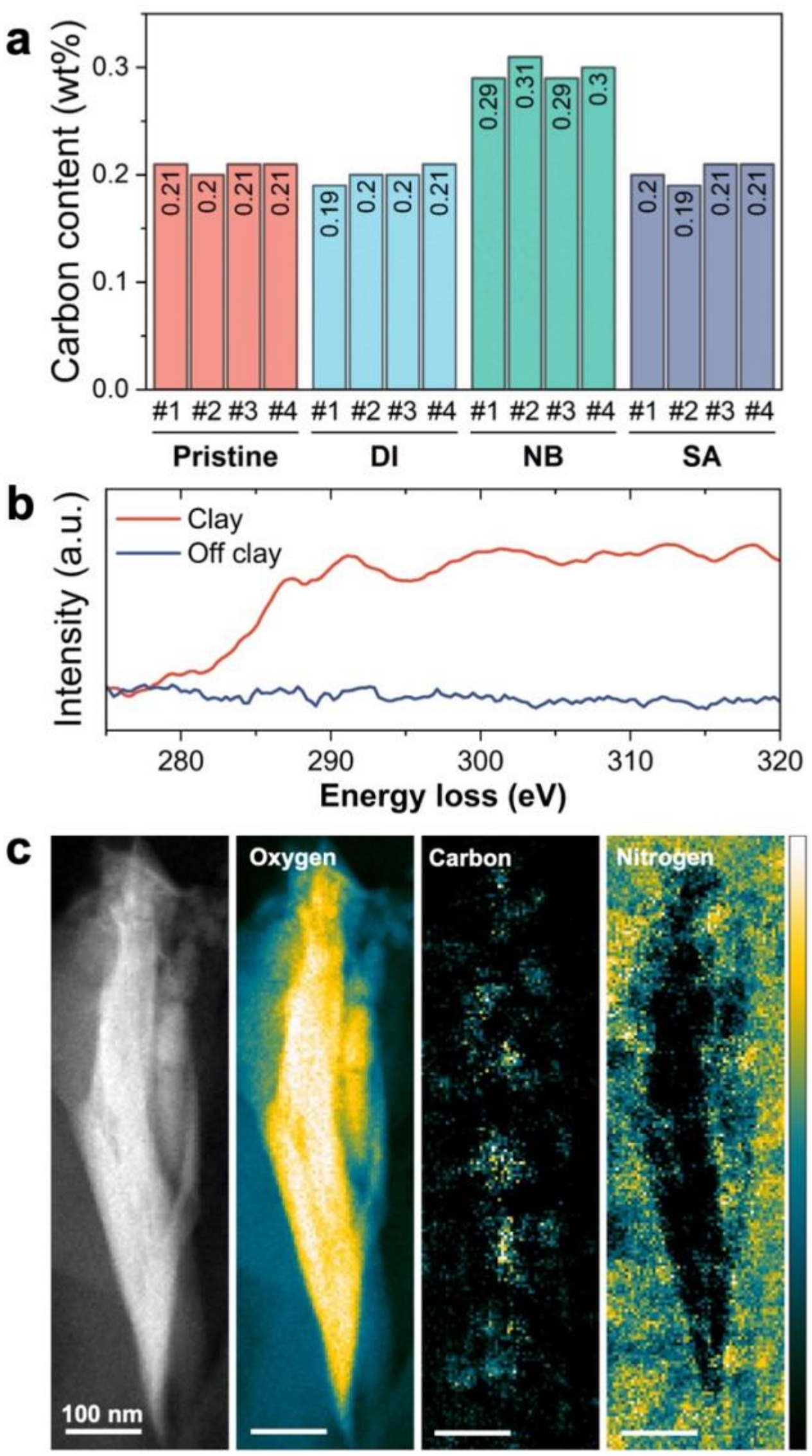

**Fig. 4. Presence of $CO_2$ species inside dried NB slurry.** **a**, EA-IRMS measurements of pristine bentonite clay, DI, NB, and SA samples. Data bars represent four independent batches measured for each sample type. **b**, STEM-EELS spectra of core-loss region for carbon K-edge, showing the distinct signature indicative of carbon species. The “Off clay” spectrum was collected on the silicon nitride window regions surrounding the clay particle. **c**, STEM-EELS mapping of the dried swollen clay in NB sample, demonstrating that carbon is localized within the clay region. The color scale on the right indicates an increased signal intensity from black to white regions.

STEM–EELS provides spatially resolved support for this interpretation. All the samples were ultraviolet-treated for 10 min and supported on silicon nitride to minimize adventitious and support-derived carbon signature. Dried NB clay shows a stronger carbon K-edge signal on the clay particle than that in the surround area (**Fig. 4b**), with carbon repeatedly detected in additional

NB samples (**figs. S9 & S10**). A feature near 291 eV is indicative of carbon–oxygen bonding (*32*), although it does not uniquely distinguish $CO_2$, bicarbonate or other carbon-containing species due to the low signal-to-noise ratio of the spectrum. In the resulting EELS maps, carbon is sparse and localized to clay-particle regions, oxygen extended across the particles, and the surrounding support shows negligible carbon (**Fig. 4c and fig. S11**). Nitrogen from the silicon nitride support remains concentrated around particle outlines. Under identical preparation and acquisition conditions, dried DI clay shows no detectable carbon (**fig. S12**). This control measurement suggests that the carbon signature in NB slurry is the consequence of carbon uptake and retention from $CO_2$-nanobubble-clay interactions rather than imaging artefacts. The EELS and IRMS measurements therefore provide complementary evidence for the preferential retention of carbon-bearing species in NB clay.

## Molecular gating effects

As water molecules ($H_2O$) enter the MMT interlayers and hydrate sodium ions, they weaken the electrostatic attraction of sodium ions to the clay layers and increase the interlayer spacing. Dissolved $CO_2$ also generates protons and bicarbonate. Protonation of surface oxygen atoms reduces the negative charge of the clay layers and decreases the interlayer repulsion, whereas $CO_2$ intercalation and bicarbonates solvation can promote interlayer expansion. The coupled interactions among $H_2O$, protons, $CO_2$ and bicarbonate may give rise to the distinctive hydration pathways, especially observed both in NB water and in SA water. To examine this hypothesis, we use first-principles calculations to separate steric, solvation and electrostatic contributions. A water-only model (model A**; Fig. 5a**) represents DI hydration. In model B, one $H_2O$ is replaced by an adsorbed proton and one bicarbonate ion (**Fig. 5b**); in model C, this pair is replaced by a neutral carbonic acid molecule (**Fig. 5c**). Interlayer spacing is defined from the average z-coordinates of the Al- and Mg-containing sheets. For matched solvent loadings, a model A cell with $n$ $H_2O$ is paired with a model B cell containing $(n - 1)$ $H_2O$, one proton and one bicarbonate ion, conserving the total number of solvent species. At low loading, model B has a larger spacing than model A (**Fig. 5d**). Sodium is incompletely hydrated, and bicarbonate enhances its solvation sufficiently to weaken sodium–clay attraction despite proton screening. At higher loading, sodium becomes fully solvated and this contribution diminishes. The adsorbed proton continues to reduce electrostatic repulsion, so model B contracts relative to model A. Replacing the charged pair with neutral carbonic acid in model C shows solely increased spacing compared to model B, particularly at high water content. The trends observed in models B and C therefore further isolates and confirms the electrostatic influence of protons.

Ensemble-averaged electrostatic potentials from constant-volume, constant-temperature simulations provided an independent examination at loadings of 9 and 21 $H_2O$. The potential difference, $\Delta\Delta\langle V \rangle_{fluid-clay}$, across the fluid–clay interface was larger in model A than in model B (**Fig. 5e,f**). Proton adsorption in model B therefore partially neutralizes the negative clay surface, weakens the interfacial electric field and suppresses further interlayer expansion.

These results support the proposed molecular gating mechanism arising from the synergistic interactions of $H_2O$, protons, $CO_2$, and bicarbonate species with swelling clay (**Fig. 5g**). In DI water, heterogeneous hydration may initiate at individual interlayers, promoting cleavage and later delamination. In $CO_2$-enriched water, neutral carbon species and bicarbonate favour early intercalation and sodium solvation, distributing water uptake across several interlayers. As hydration proceeds, the adsorbed protons increasingly screen the negative clay surfaces and limit further separation. The competition therefore presents a molecular gating effect that permits initial crystalline swelling while suppressing runaway late-stage opening. It also rationalizes the NB–SA divergence: both waters share $CO_2$-driven proton chemistry, whereas a persistent $CO_2$ nanobubble reservoir can sustain intercalating species near the clay and modestly increase retained carbon and hydrated spacing. This mechanism connects the calculated solvent-loading-dependent trends to the observed clay characteristics spanning early dynamics to aged microstructure. Altogether, the altered solution chemistry in $CO_2$ nanobubble water presents a unique gating effect to regulate clay-water interactions, essential to engineering desired properties of swelling clays.

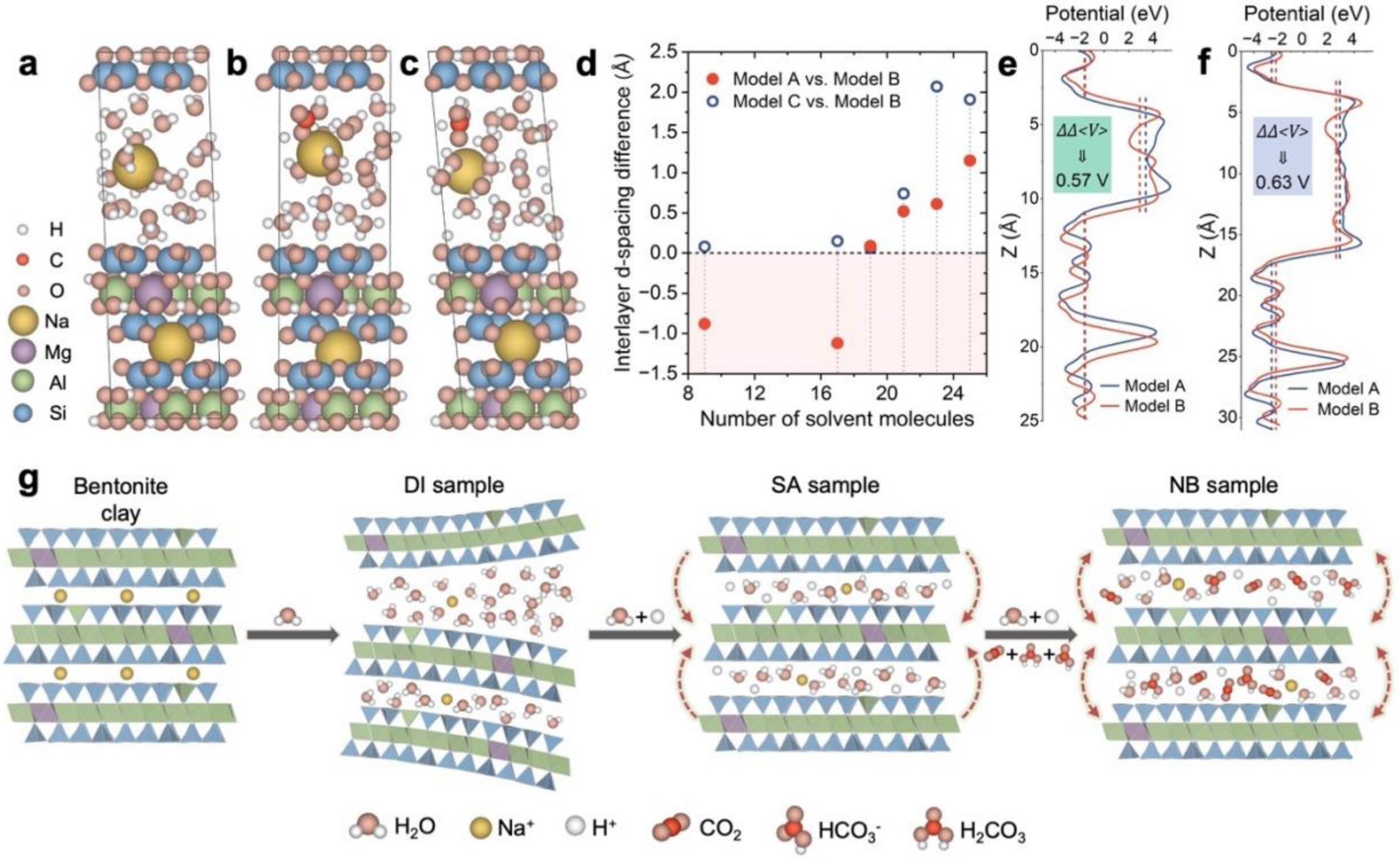

**Fig. 5**. **Synergistic interaction of protons, $CO_2$, and bicarbonate species on clay swelling properties and schematic summary of the molecular gating effect.** **a-c**, Bulk bentonite models with 19 $H_2O$ **(a)**, with 18 $H_2O$, one bicarbonate ion and one proton adsorbed on an oxygen atom **(b)**, and with 18 $H_2O$ and one carbonic acid molecule **(c)**. **d**, Interlayer spacing differences predicted by DFT between model A & B, and model B & C with respect to increasing $H_2O$. **e & f**, Electrostatic potential along the z-direction of model A (blue) & B (red) for 9 $H_2O$ (**e**) and 21 $H_2O$ (**f**), respectively. The dashed lines in the graph depict the difference in the mean electrostatic potential between the interlayer fluid and the inorganic clay framework ($\Delta\Delta\langle V\rangle_{fluid-clay} = \Delta\langle V\rangle_{model\ A} - \Delta\langle V\rangle_{model\ B}$), evaluated for systems containing 9 and 21 $H_2O$. Note that the electrostatic potential profiles for the two models in each graph do not perfectly overlap because of differences with interlayer spacing, which shift the z-coordinates of the fluid–clay interface. **g**, Schematic summarizing the distinct swelling process in DI, NB and SA samples, highlighting the molecular gating effect among protons, $CO_2$ and bicarbonate species.

## Discussion

Direct observations spanning time and length scales reveal how aqueous $CO_2$ speciation directs the swelling pathways of layered clay materials and thereby governs its macroscopic viscoelastic response. LPEM resolves the early divergence between localized and distributed interlayer expansion. Cryo-EM shows how these pathways persist as distinct aged microstructures. Spectroscopy and first-principles calculations identify the competing contributions of molecular intercalation and electrostatic screening. This multiscale structure-property relationship explains why $CO_2$-enriched water preserve stacked clay architectures and reduce viscosity by more than an order of magnitude. The similar characteristics of distributed interlayer expansion and slurry behaviors in the $CO_2$-nanobubble-enriched water and $CO_2$-saturated water identify dissolved gas as the dominant factor, whereas the varied viscosity values implicate a profound influence of nanoscale $CO_2$ reservoirs in the nanobubble water. This study provides a framework to tune clay swelling without heavy chemical additives, with potential applications in drilling fluids, contaminant remediation, and critical-mineral recovery. More broadly, our findings establish $CO_2$-nanobubble-enriched solution speciation as a materials-design variable for controlling structural transformations and collective mechanics of responsive layered materials in liquids.

# Materials and Methods

## Bentonite sample preparation

Na-dominated Wyoming bentonite (National® WP1000; *Cebo Holland BV*) was dispersed separately in DI water, $CO_2$-nanobubble water and $CO_2$-saturated water at 10 or 15 wt.%. Each slurry was allowed to swell freely for 1 day and was then mixed with a rotor at 600 r.p.m. for 1 min to disperse the particles. Samples were then collected from the stock slurries for measurements. Clay slurries with 15 wt.% of clay loading were used for flow-visualization, rheology, EA-IRMS and EELS measurements. Clay slurries with 10 wt.% of clay loading was used for cryo-EM measurements.

## Nanobubble water preparation

The $CO_2$-nanobubble water was produced by a membrane-based generator (LOTUS, Moleaer, CA). $CO_2$ gas (99.9%, PRAXAIR) was introduced to the generator at a constant 20 psi while DI water circulated through a closed loop at 10 psi and 10 gallons per minute. Nanobubble water was collected after 170 passes and immediately mixed with bentonite.

## XRD and refinement

X-ray diffraction (XRD) data were collected on a Bruker D2 Phaser diffractometer using Cu $K_\alpha$ radiation. Patterns were acquired with a step size of 0.01° and a counting time of 1 s per step. Rietveld refinements were performed using the BGMN refinement engine (*33*). To account for sample-height effects, the sample displacement parameter (EPS2) was allowed to vary between -0.05 and 0.05. For each phase, up to 5% lattice strain was permitted. Peak shapes were modeled using Cauchy-square broadening ($r_p=4$), with the width parameters $k_1$, $k_2$, and $B_1$, refined to achieve the best fit. Spherical harmonic function was used to fit the intensity variation brought up by preferred orientation.

## Fluid dynamics visualization

5 mL slurry samples were collected from the three types of slurry stock 2 days after mixing. Samples were transferred to vertically mounted pipettes with a 2.35-mm tip and allowed to drip under gravity. A Sony FDR-AX100 4K camcorder recorded the process at 120 frames per second.

## Flow analysis and simulation

Videos were recorded at 120 frames per second in MP4 format and converted to sequential TIFF images. Frames were colour-corrected and thresholded in ImageJ to isolate the droplet as a red foreground against a black background. A brightness threshold of 40 was applied in HSB colour space, with identical hue and saturation ranges used for all samples. The minimum filament-neck diameter was measured frame by frame until detachment, and radius–time data were exported as CSV files and analysed in Python. The thinning velocity, dR/dt, was calculated from the minimum neck radius (*34*). Surface tension was not measured independently. The capillary-thinning data therefore support relative comparisons but not absolute viscosity estimates. Axisymmetric, incompressible two-phase flow was simulated in Basilisk using a geometric volume-of-fluid interface treatment, adaptive Cartesian refinement, gravity and surface tension (*35*, *36*). The aqueous phase was represented by a Papanastasiou-regularized Herschel–Bulkley law (*31, 37*), with fitted parameters detailed in table S1. The common nozzle geometry and assigned surface tension ($0.0715\ N\ m^{-1}$) were held fixed; a common density of $1,102\ kg\ m^{-3}$ was provisionally assigned, so between-sample differences were not attributed to density. Effective inlet flow rates were calibrated against the videos (130, 340.359 and $4.559\ nL\ s^{-1}$ for NB, SA and DI, respectively). NB and SA were refined to level 9 and DI to level 7. Simulated silhouettes were registered to the experimental profiles and assessed over case-specific windows in which segmentation and registration were reliable, using intersection over union, neck width, axial length and event timing. The Herschel–Bulkley model was sufficient for NB. For SA, an effective Maxwell-type branch (G = 2.5 Pa; elastic fraction = 0.50) was required to delay pinch-off (*38*); these morphology-calibrated values are not independently measured extensional material constants. Operational yielding was defined by $\tau_{eq}/\tau_y > 1$, and the reported deformation rate $\dot{\gamma} = (2D:D)^{1/2}$ contains both shear and extensional contributions. NB and SA were almost completely yielded near last contact, whereas only 5.1% of the rendered DI liquid area was yielded. The yield-to-capillary ratios were 0.028 for NB, 0.013 for SA and 1.25 for DI. Relative to NB, DI had an approximately 44-fold higher yield stress, 67-fold higher consistency and 29-fold lower calibrated inflow, producing plug-like motion with deformation concentrated near the inlet, interface and neck. The DI model reproduced the slow pre-terminal evolution but not the final abrupt collapse, therefore being a qualitative measure.

### *In situ* liquid phase electron microscopy

Carbon film TEM grids were used for fabricating liquid cells. Clay and solution were loaded on separate Cu grids following the procedure in fig. S5. The clay-bearing grid was oxygen-plasma-treated to increase wettability. The solution-bearing grid was untreated so that droplets remained spatially isolated on the carbon film. The sandwiched liquid cell was mounted onto a single-tilt TEM holder and inserted in the TEM column for imaging. A Thermo Fisher (FEI) ThemIS 60-300 STEM/TEM with a post-specimen image corrector was used for *in situ* imaging, and an electron dose rate of about $500\ e^{-}\ Å^{-2}\ s^{-1}$ was used for the study.

### Cryogenic electron microscopy

Aged clay slurry samples were used for cryo-EM measurements. The samples were loaded onto a Gatan 915 cryo-transfer holder and measured in a Thermo Fisher (FEI) ThemIS 60-300 STEM/TEM with a post-specimen image corrector. The HAADF-STEM images were captured using 300 kV with a probe current of 0.504 pA in the same ThemIS microscope. The TEM images were taken using 300 kV with an electron dose rate of $800\ e^{-}\ Å^{-2}\ s^{-1}$.

### Viscosity measurement

Steady-shear viscosity was measured with a TA Instruments DHR-2 rheometer using a 20-mm parallel-plate geometry at 18 °C. Shear rate was ramped from 1 to $4,000\ s^{-1}$, and each point was recorded after 30 s under steady shear.

### EA-IRMS measurements

Sample aliquots of ~60 milligrams for carbon concentrations of clay minerals were weighed and encapsuled in 9 x 10 mm Sn capsules (Elemental Microanalysis Ltd., Okehampton, UK). The capsules were then loaded into a zero blank autosampler connected to an ECS 4010 Elemental Analyzer (Costech Analytical Technologies Inc., Valencia, USA) coupled to a Delta $V^{plus}$ isotope ratio mass spectrometer (Thermo Fisher Scientific, Bremen, Germany). Based on laboratory standards associated with the runs, the analytical precision on concentrations yields ± 2.5% of the reported carbon concentration values.

### STEM-EELS measurements

EELS results were collected under 300 kV, using the TEAM I microscope equipped with a Gatan K3 camera. The zero-loss peak exhibited a full width at half maximum of 110 meV, and a 10 meV dispersion was used for spectrum collection. Data were collected with a beam current of 17 pA, a camera length of 60 nm, a pixel dwell time of 100 ms and a step size of 0.5 nm.

### Computational model selection and validation

The bulk structure of montmorillonite was sourced from the Inorganic Crystal Structure Database (ICSD) and subsequently relaxed. To remain consistent with the ensemble-averaged experimental structure while keeping the calculations computationally tractable, we constructed a symmetric 2x1 supercell. In this model, one Al atom in each Al-layer was replaced by Mg. We further approximated the experimental composition by neglecting Al substitution in the tetrahedral Si layer, as its concentration is very low and reproducing the experimental loading would require a substantially larger supercell (we refer to this system as pristine MMT model A in figure captions). After relaxation of the atomic positions and cell volume, the resulting model reproduced the experimental lattice parameters as table S2 shows. We note that the Mg concentration in our model is higher than the experimental value for two reasons. First, the symmetric cell was chosen to preserve structural symmetry and thus maintain computational tractability. Second, the omission of Al substitution in the tetrahedral Si layer removes a source of negative charge in the clay layer, which must be compensated in the model. As a validation test, we also constructed an alternative model that included Al substitution in the Si layer at a higher-than-experimental concentration, thereby introducing negative charge at that layer, while setting the Mg concentration to the experimental observed value (we refer to this system as pristine MMT model B in figure caption). The electrostatic potentials of the two models are similar (fig. S13), suggesting that the negative charge is delocalized throughout the clay layer.

### Electronic structure calculations

All the electronic structure calculations were carried out within the density functional theory (DFT) framework, using the Vienna *ab initio* simulation package (VASP) (*39*, *40*), version 5.4.4. The exchange–correlation energy was described by the Perdew–Burke–Ernzerhof (PBE) functional within the generalized gradient approximation (GGA) (*41*). The core electrons were described by the projector-augmented wave function (PAW) method (*42*, *43*) and the VASP-recommended pseudopotentials (v54) were used for all elements. The Al 3s and 3p electrons; C 2s and 2p electrons; H 1s electrons; Na 2p and 3s electrons; O 2s and 2p electrons; Mg 3s electrons and the Si 3s and 3p electrons are treated as valence electrons. The energy cutoff of the wave function was set at 800 eV and the Brillouin zone was sampled using the G-centered 7 x 4 x 2 K-mesh. A maximum force convergence criterion of 0.02 eV $Å^{-1}$ was used in the relaxation, and the convergence threshold of $10^{-6}$ eV was used for the self-consistency loop.

### *Ab initio* molecular dynamics simulations

Canonical-ensemble (NVT) *ab initio* molecular dynamics (AIMD) simulations were performed using VASP version 5.4.4, with the same computational settings described above for the electronic structure calculations. A time step of 1 fs was used, and the temperature was maintained at 300 K using a Nosé-Hoover thermostat with three chains. Each simulation was run for 7 ps, from which 51 snapshots were selected to calculate the ensemble-averaged electrostatic potentials shown in Figs. 5e&f. The planar-averaged electrostatic potential was smoothed with a 2.5 Å moving-average window and subsequently averaged over an ensemble of 51 configurations. The dashed line marks the mean of the smoothed, ensemble-averaged potential over the selected z-window which denotes the region with the solvent. The dotted lines mark the mean of the potential over the remaining region of the simulation cell.

### Sample loading into nanochannel chips

Nanochannel chips (Insight Chips ApS.) were used to observe *in situ* swelling of bentonite clay particles as recorded in movies S15 & S19 to provide extra evidence of corresponding swelling behaviours. The nanochannel chip was selected with a channel height approximately 50% larger than the particle diameter to permit particle entry while minimizing the liquid thickness. The chip inlets were punctured with a syringe needle, and approximately 1 µl of sample was applied to one inlet; capillary forces distributed liquid and particles through the channels. After insertion into the TEM holder and identification of a particle, tubing connected a water-filled syringe to the rear of the holder. Gentle pressure drove water through the internal tubing to the chip, and the dry-to-wet transformation of the selected particle was recorded.

## Acknowledgements

We thank Chengyu Song for the help with EELS measurements at Molecular Foundry. D.C. thanks Insight Chips ApS. for assistance with the *in situ* LPEM comparison experiments presented in movies S15 & S19.

## Funding

This work was supported by the U.S. Department of Energy, Office of Science, Office of Basic Energy Sciences (BES), Materials Sciences and Engineering Division under contract no. DE-AC02-05-CH11231 within the in situ TEM program (KC22ZH). D.C. thanks the support by the U.S. Department of Energy, Office of Science, Office of Basic Energy Sciences, Materials Sciences and Engineering Division under contract no. DE-AC02-05-CH11231 (D2S2 program, KCD2S2). C.C. was supported by the Laboratory Directed Research and Development Program of Lawrence Berkeley National Laboratory. This work was supported as part of the Center for Enhanced Nanofluidic Transport (CENT), an Energy Frontier Research Center funded by the U.S. Department of Energy, Office of Science, Basic Energy Sciences under Award DE-SC0019112. Computational support is from the LLNL Grand Challenge Program. The work at the Lawrence Livermore National Laboratory was performed under the auspices of the U.S. Department of Energy under Contract DE-AC52-07NA27344. Work at the Molecular Foundry of Lawrence Berkeley National Laboratory (LBNL) was supported by the U.S. Department of Energy under contract no. DE-AC02-05-CH11231. This work used Theory and Computation resources of the Center for Functional Nanomaterials (CFN), which is a U.S. Department of Energy Office of Science User Facility, at Brookhaven National Laboratory under Contract No. DE-SC0012704.

## Author Contributions

D.C., C.C. and H.Z. conceived the research idea and designed the experiments. D.C. performed TEM measurements and analysis with the help from D.L., C.S. and P.E. C.C. prepared samples for TEM, rheology and GC measurements. C.C. performed video recording with D.C. and K.T. S.S., D.L. and T.A.P. performed DFT calculation and analysis. Y.F. performed XRD measurement and refinement. D.C. and K.T. performed fluid dynamics simulation. E.A.D. performed rheology measurements. M.B. performed EA-IRMS measurements. D.C., C.C. and H.Z. co-wrote the manuscript. All authors have participated the discission and commented on the manuscript. This work was performed under the supervision of H.Z.

**Competing interests**: The authors declare no competing interests.

**Data and materials availability**: All data generated or analyzed in this study are included in the article and its Supplementary Materials.

## Supplementary Materials

Figs. S1 to S13
Tables S1 and S2
Movies S1 to S20